\documentclass[letterpaper, 10 pt, conference]{ieeeconf}
\IEEEoverridecommandlockouts
\usepackage{graphicx}
\usepackage[hidelinks]{hyperref}
\usepackage{dsfont}
\usepackage{enumerate}%
\usepackage{cite}
\usepackage{balance}
\usepackage{pgfplots}
\usepackage{pgfplotstable}
\pgfplotsset{compat=1.18}
\usepackage{units}
\usepackage{booktabs}

\usepackage{amsmath,amsthm,amssymb}

\usepackage{subcaption}

\usepackage{tikz}
\usetikzlibrary{arrows.meta, positioning}

\usepackage[capitalize]{cleveref}
\Crefname{lemma}{Lemma}{Lemmas}
\Crefname{proposition}{Proposition}{Propositions}
\Crefname{assumption}{Assumption}{Assumptions}

\theoremstyle{definition}

\newcommand{\R}{\mathds{R}}
\newcommand{\N}{\mathds{N}}

\newcommand{\K}{\mathcal{K}}

\usepackage{soul}
\usepackage{bm}

\title{\LARGE \bf
Input--Output Koopman Modeling and Predictive Control\\of a Pneumatic Artificial Muscle
}

\author{Johannes Heeg$^{1}$, Tomislav Bazina$^{2}$, and Ervin Kamenar$^{2}$%
\thanks{$^{1}$Johannes Heeg is with the Optimization-based Control Group, TU
Ilmenau,
Ilmenau,
Germany {\tt\small johannes.heeg@tu-ilmenau.de}.}
\thanks{$^{2}$T. Bazina and E. Kamenar are with the University of Rijeka, Faculty of Engineering, Rijeka, Croatia {\tt\small tbazina@riteh.uniri.hr, ekamenar@uniri.hr}.}
\thanks{Johannes Heeg gratefully acknowledges support from the Deutsche Forschungsgemeinschaft (DFG, German Research Foundation) within the research unit ALeSCo~--~\textbf{A}ctive \textbf{Le}arning in \textbf{S}ystems and \textbf{Co}ntrol, project ID 535860958.}
\thanks{The work of T. Bazina and E. Kamenar is supported by the Croatian Science Foundation under grant UIP-2025-02-1541 and by the University of Rijeka, Croatia, through project uniri-iz-25-116, financed by the European Union---NextGenerationEU.}
}

\begin{document}

\maketitle
\thispagestyle{empty}
\pagestyle{empty}

\begin{abstract}

    Pneumatic artificial muscles (PAMs) offer high power-to-weight ratios and intrinsic compliance, but their nonlinear and hysteretic dynamics complicate accurate displacement control. This paper develops a data-driven predictive control approach using only valve-command and displacement measurements, without requiring an explicit physical model or additional sensing. We learn linear and bilinear Koopman models with neural-network observables from input--output histories and use them for Koopman-based predictive control~(KPC). Experiments on a PAM test bench show that the bilinear model achieves lower prediction errors than the linear model.
    Compared with a proportional-integral (PI) controller,
    linear KPC reduces the root-mean-square tracking error by \unit[51]{\%}, while bilinear KPC achieves a reduction of \unit[68]{\%}. Both KPC schemes produce smoother control inputs, reducing input total variation by approximately \unit[40]{\%}.

\end{abstract}

\section{Introduction}

\noindent
Pneumatic artificial muscles (PAMs) offer high power-to-weight ratios and intrinsic compliance, making them attractive actuators for human–robot interaction and rehabilitation robotics~\cite{daerden2002,liu2020}.
PAMs produce motion by contracting when pressurized. In the McKibben design, this contraction results from a braided sheath constraining the expansion of an elastic inner tube. This mechanism creates a nonlinear relationship between pressure, contraction, and force, while friction introduces hysteresis, making accurate modeling and displacement control challenging~\cite{tondu2012,haggerty2023control}.

To address these challenges, various control strategies have been
proposed. For example, proportional-integral-derivative (PID) and
linear-quadratic-integral (LQI) controllers can be augmented
with feedforward control and creep compensation to improve
tracking performance~\cite{bazina2026a}.
Andrikopoulos et al.~\cite{andrikopoulos2013} develop a switching
model predictive control (MPC) scheme based on piecewise-affine models that distinguish
inflation and deflation. Their approach requires structured
identification experiments, pressure sensing, and online
velocity estimation.
Brown and Xie~\cite{brown2025} demonstrate favorable
tracking performance compared with PID and iterative learning
control using MPC with a simplified mass--spring--damper model,
but identify its parameters for the individual motion conditions.
These results highlight the potential of MPC for accurate PAM
tracking, together with its ability to account for actuator
constraints.
However, obtaining suitable predictors can require systematic experiments for system identification, additional state information, or motion-specific parameter fitting.
We seek a predictive control approach that achieves accurate
PAM displacement tracking while respecting actuator constraints,
using only valve-command and displacement data for modeling
and control. In particular, the predictor should capture the
relevant dynamics without requiring an explicit physical model
or additional sensor measurements, while retaining a structure suitable
for efficient online optimization.

Koopman-based modeling offers a framework for learning structured
predictors of nonlinear dynamics from data~\cite{strasser2025,mezic2026koopman}.
The Koopman operator describes nonlinear autonomous dynamics
through the linear evolution of observable
functions~\cite{mezic2005,rowley2009}.
Extensions incorporate control inputs into data-driven Koopman modeling~\cite{williams2016a}.
A common finite-dimensional approximation is a linear Koopman
model with an additive input term~\cite{proctor2016a}.
However, this structure can introduce a bias when modeling nonlinear
controlled systems~\cite{heeg2026}.
Bilinear models offer more flexibility by allowing for state-dependent input
effects~\cite{surana2016,bruder2021advantages}.
By using delay embeddings, Koopman models can be learned from input--output data; see~\cite{strasser2026koopman} and the references therein.

Constructing a finite-dimensional Koopman model requires choosing
a set of observables, which influences both prediction accuracy
and model complexity. Neural networks enable these observables to be learned directly from
data~\cite{takeishi2017,lusch2018}, potentially yielding compact,
accurate models~\cite{li2017,yeung2019}.
Guo et al.~\cite{guo2025} extend joint learning of observables and
Koopman operators to controlled nonlinear systems by treating control
inputs as parameters of the operator.
For partially observed systems, Otto et al.~\cite{otto2024}
identify bilinear latent dynamics using expectation maximization, implicitly learning the observables from input--output data.

The structure of Koopman predictors also facilitates their use in MPC.
Korda and Mezi\'{c}~\cite{korda2018} formulate MPC with linear Koopman
predictors, retaining the computational advantages of linear MPC.
For bilinear predictors, Folkestad and Burdick~\cite{folkestad2021}
exploit the model structure within sequential quadratic programming
and demonstrate improved tracking compared with linear Koopman MPC
on a simulated planar quadrotor.
Kanai and Yamakita~\cite{kanai2022} combine a time-varying linear
predictor constructed from previously predicted states with
prediction-error correction to reduce computational cost.
Beyond computational efficiency, recent work establishes asymptotic
stability under suitable approximation-error bounds~\cite{schimperna2026}
and develops robust tube MPC that explicitly accounts for bilinear
Koopman model mismatch~\cite{jong2026}.

\begin{figure}[!t]
    \centering
    \includegraphics[width=1.0\linewidth]{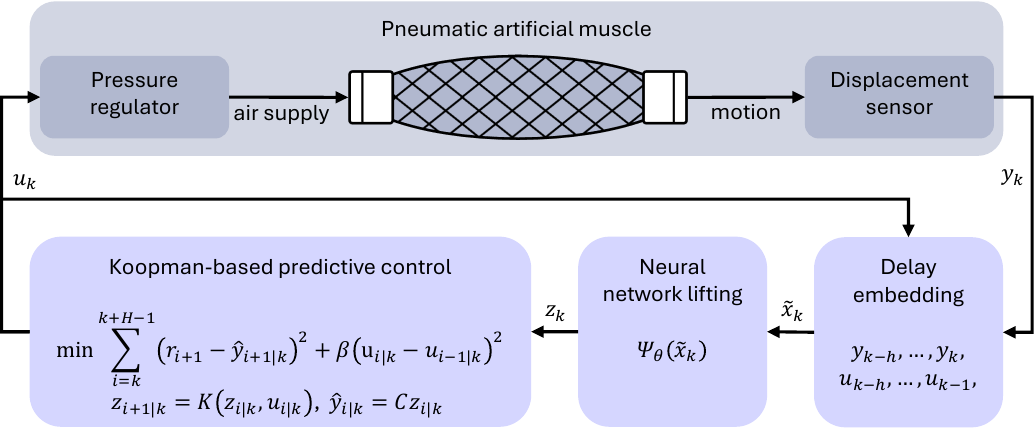}
    \caption{Controlling a pneumatic artificial muscle (PAM) with Koopman-based predictive control (KPC).}
    \label{fig:one}
\end{figure}

This work develops and experimentally evaluates an input--output Koopman-based predictive control approach for PAM displacement tracking, summarized in \Cref{fig:one}. We learn linear and bilinear Koopman models with neural-network observables from valve-command and displacement histories, without requiring an explicit physical model or additional sensor measurements. We compare the prediction accuracy of both model structures and the closed-loop tracking performance of the resulting controllers, which enforce voltage constraints and penalize input variation. Experiments on a PAM test bench further compare tracking error and control smoothness against a proportional-integral (PI) baseline.

The remainder of this paper is organized as follows.
\Cref{sec:methods} presents the input--output Koopman modeling approach and
predictive controller. \Cref{sec:experiments} describes the experimental setup
and evaluates model accuracy and reference tracking.
\Cref{sec:conclusion} concludes the paper.

\smallskip

\noindent \textbf{Notation}:
We denote the real numbers and nonnegative integers by $\R$ and $\N_0$, respectively.
For integers $a\le b$, we define $[a:b]:=\{a,a+1,\dots,b\}$.
The notation $(x_k)_{k\in I}$ denotes a sequence indexed by an integer index set $I$.
The subscript $i|k$ indicates a prediction or plan for time step $i$ computed at time step $k$.
We use $\hat y$ for predicted outputs and an overbar for nominal quantities.

\section{Methods}
\label{sec:methods}

\noindent
We first formulate the displacement-control problem and describe the input--output Koopman modeling approach. Then, we present Koopman-based predictive control (KPC), an MPC scheme using the Koopman models.

\subsection{Problem Statement}

\noindent
We consider displacement control of a PAM actuated through a
proportional pressure regulator.
At time step~$k$, the control input $u_k\in\R$ is the voltage command supplied to the regulator, and the measured output $y_k\in\R$ is the axial displacement
of the PAM.
We represent the dynamics by the discrete-time system
$$x_{k+1}=f(x_k,u_k),\qquad y_k=g(x_k),$$
where $x_k\in\R^n$ denotes the state.
An explicit physical model is unavailable, and model identification
and control rely only on valve-command voltages and measured
displacements.

Given a displacement reference $(r_k)_{k\in\N_0}$, our objective
is to achieve accurate tracking while limiting changes in the
valve-command voltage and satisfying the input constraints
$\underline u\le u_k\le\overline u$. To this end, we seek an
input--output predictor learned from recorded data and a predictive
controller that uses this predictor.

\begin{figure*}[!ht]
    \centering
    \includegraphics[width=1\linewidth]{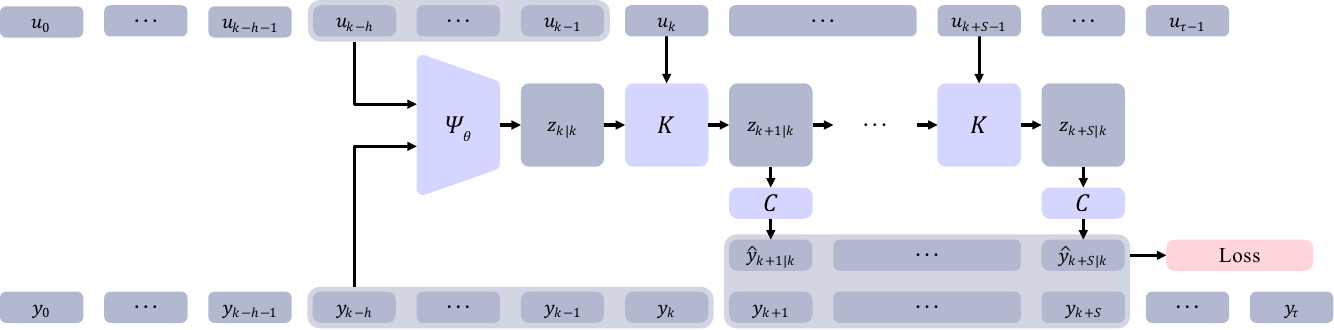}
    \caption{Illustration of Koopman model training for one input--output sequence. The learned lifting $\Psi_\theta$ maps the input--output history (the delay embedding $\tilde x_k$) to the initial lifted state $z_{k|k}$. The Koopman model $K$ propagates this state over $S$ steps using recorded control inputs. Predicted outputs $\hat y_{k+i|k}=Cz_{k+i|k}$ are compared with measured outputs $y_{k+i}$, $i\in[1:S]$, to compute the mean squared prediction loss used to jointly optimize the neural network parameters and model matrices.}
    \label{fig:nn_training}
\end{figure*}

\subsection{Input--Output Koopman Modeling}

\noindent To learn a mathematical model from data, we make use of Koopman operator theory.
For a fixed input $u$, the Koopman operator $\K_u$ acts on observable functions $\psi: \R^n \to \R$, or observables for short, through the identity
$$(\K_u\psi)(x) := \psi(f(x, u)).$$
This identity defines the Koopman operator as a linear operator acting on the infinite-dimensional space of observables~\cite{haseli2025two}.
For modeling and control purposes, the action of the Koopman operator can be approximated from data over a finite-dimensional subspace of observables, defined as the span of a set
of observables $\{\psi_1, \dots, \psi_N\}$.

The lifting maps the state to $z_k:=\Psi(x_k)$, where $\Psi(x):=[\psi_1(x),\dots,\psi_N(x)]^\top$. We choose the observables to admit linear output reconstruction $y_k=Cz_k$, with $C\in\R^{1\times N}$, and consider two structured approximations of the controlled lifted dynamics. These differ in how the input enters the lifted dynamics. A popular choice is the linear Koopman model
\begin{equation}
\label{eq:koop_linear}
    z_{k+1} \approx K_\mathrm{lin}(z_k, u_k):=Az_k + Bu_k,
\end{equation}
where $A\in\R^{N\times N}$ and $B\in\R^{N\times1}$ are the model matrices.
To allow for state-dependent input effects, we also consider the bilinear Koopman model
\begin{equation}
\label{eq:koop_bilinear}
    z_{k+1} \approx K_\mathrm{bil}(z_k, u_k):=\left(A_0 + u_kA_1 \right) z_k,
\end{equation}
where $A_0,A_1\in\R^{N\times N}$ are the model matrices.

Motivated by delay embedding results for forced systems~\cite[Theorem~3.4]{stark1999}, we use a finite input--output history as a state surrogate~$\tilde x$.
At time step~$k$, the delay embedding consists of the $h+1$ most recent output measurements and the $h$ preceding inputs:
$$\tilde x_k:=(y_{k-h}, \dots, y_k, u_{k-h}, \dots, u_{k-1}) \in \R^{2h+1}.$$
Henceforth, we consider observables $\psi_1(\tilde x), \dots, \psi_N(\tilde x)$ defined on the delay embedding space and a corresponding lifting. Moreover, we fix $\psi_1(\tilde x_k)=1$ (preserved by the dynamics) to allow for offsets and $\psi_2(\tilde x_k)=y_k$ (up to scaling) to obtain the output reconstruction matrix $C=[0,1,0,\dots,0]$.

To learn a compact lifting,
we parameterize the trainable part of the lifting by a neural network and learn its parameters jointly with the model matrices.
The training procedure described below is based on~\cite{beintema2023}.

Let $\Psi_\theta: \R^{2h+1} \to \R^N$ be the resulting lifting function, with~$\theta$ denoting the neural network parameters, and let an input--output trajectory $(u_0, \dots, u_{\tau-1}), (y_0, \dots, y_{\tau})$ be given.
We extract all $M=\tau-h-S+1$ prediction sequences of length~$S$ with starting times $k\in[h:\tau-S]$.
Each model is initialized from the history $\tilde x_k$ and predicts the subsequent $S$ outputs. We jointly optimize the lifting parameters~$\theta$ and the model matrices by minimizing the mean squared output prediction loss:
\begin{gather*}
    \min \frac{1}{MS}\sum_{k=h}^{\tau-S}\sum_{i=1}^{S}(y_{k+i}-\hat y_{k+i|k})^2\\
    \begin{aligned}
    \text{s.t.}\quad &\forall\,k\in[h:\tau-S],\; i\in[1:S]:\\
    &z_{k|k}=\Psi_\theta(\tilde x_k),\\
    &z_{k+i|k}=K(z_{k+i-1|k},u_{k+i-1}),\\
    &\hat y_{k+i|k}=Cz_{k+i|k}.
    \end{aligned}
\end{gather*}
Here, $K$ denotes either the linear model $K_\mathrm{lin}$ or the bilinear model $K_\mathrm{bil}$. The optimized model matrices are $(A,B)$ and $(A_0,A_1)$, respectively.
The training objective reflects the intended use of the model for multistep output prediction. Consistency between predicted lifted states and lifted measurement histories is not enforced explicitly, but enters the objective only through its effect on the predicted outputs.
We solve this problem using gradient-based optimization.
The procedure for one sequence is illustrated in \Cref{fig:nn_training}.

\subsection{Koopman-Based Predictive Control}

\noindent
We use an MPC scheme based on the learned Koopman predictor, termed Koopman-based predictive control (KPC).
At every time step~$k$, KPC optimizes the input sequence $(u_{k+i-1|k})_{i\in[1:H]}$ over a prediction horizon of $H$ steps, given the delay embedding~$\tilde x_k$ and the reference segment $(r_{k+i})_{i\in[1:H]}$:
\begin{gather}
    \min \sum_{i=1}^{H}\Bigl[(r_{k+i}-\hat y_{k+i|k})^2
     +\beta(u_{k+i-1|k}-u_{k+i-2|k})^2\Bigr] \nonumber\\
    \begin{aligned}
    \text{s.t.}\quad &\forall i\in[1:H]: \\
    &u_{k-1|k}=u_{k-1},\quad z_{k|k}=\Psi_\theta(\tilde x_k), \\
    &z_{k+i|k}=K(z_{k+i-1|k},u_{k+i-1|k}), \\
    &\hat y_{k+i|k}=Cz_{k+i|k},\quad
      \underline u\le u_{k+i-1|k}\le\overline u.
    \end{aligned} \label{eq:kpc_cost}
\end{gather}
Here, $u_{k-1}$ denotes the previously applied input, and $\beta>0$ weights the input-change penalty. The first optimized input is applied as $u_k:=u_{k|k}$. At the next time step, the history is updated with the new measurement and applied input, and the optimization is repeated.

The structure of~\eqref{eq:kpc_cost} depends on the chosen
predictor. With the linear Koopman model, it is a convex quadratic
program~(QP)~\cite{korda2018}. With the bilinear model, the products of lifted
states and inputs generally make the problem nonconvex.
At each control update at time step~$k$, we approximately solve
the bilinear MPC problem by successive linearization, yielding
a sequence of convex QPs as follows.

To construct the local QP at iteration $j$, we
roll out the bilinear model from $z_{k|k}$ using a nominal input
sequence $(\bar u_{k+i-1|k}^{(j)})_{i\in[1:H]}$, obtaining the
nominal state sequence $(\bar z_{k+i|k}^{(j)})_{i\in[0:H]}$. Linearizing with respect
to both the lifted state and the input, as in~\cite{folkestad2021}, gives
$$
\begin{aligned}
z_{k+i|k}
&= \left(A_0+\bar u_{k+i-1|k}^{(j)}A_1\right)
z_{k+i-1|k}\\
&\quad + A_1\bar z_{k+i-1|k}^{(j)}
\left(u_{k+i-1|k}-\bar u_{k+i-1|k}^{(j)}\right),
\end{aligned}
$$
for $i\in[1:H]$. Substituting these affine dynamics
into~\eqref{eq:kpc_cost} yields a QP with the original cost
and voltage bounds. We additionally constrain the inputs to
remain close to the nominal sequence:
$$
|u_{k+i-1|k}-\bar u_{k+i-1|k}^{(j)}|\le\delta,
\qquad i\in[1:H],
$$
where $\delta>0$ is the input trust-region radius.

The optimized inputs become the nominal sequence for the next
iteration, and the bilinear model is rolled out and linearized
again. We perform up to a prescribed number of iterations,
initializing subsequent control updates by shifting the previously
optimized input sequence. For both the linear controller and the
local bilinear QPs, the lifted states are eliminated through the
affine prediction equations, leaving only the planned inputs as
optimization variables.

\section{Experimental Results}
\label{sec:experiments}

\noindent We first describe the experimental setup and data collection and then compare the prediction performance of the linear and bilinear Koopman models. Afterwards, we evaluate the resulting KPC schemes for tracking a displacement reference on the real PAM. The reported results are based on individual training and tracking runs.

\subsection{Experimental Setup}

\begin{figure}
    \centering
    \includegraphics[width=1.0\linewidth]{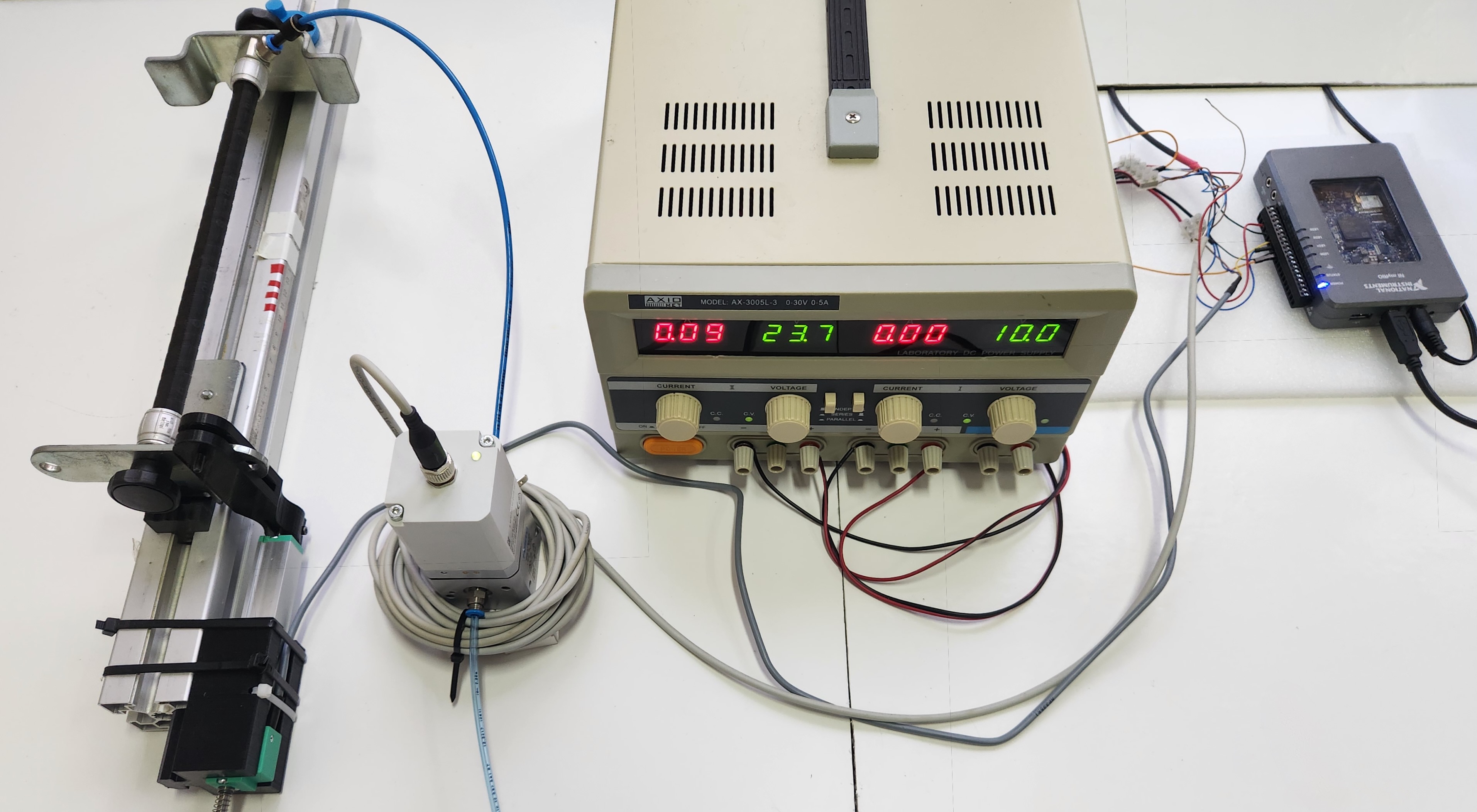}
    \caption{Experimental setup for PAM displacement control, showing the PAM mounted in a guided carriage, the displacement sensor, the proportional pressure regulator, the power supply, and the NI myRIO interface.}
    \label{fig:experimental_setup}
\end{figure}

\noindent
The experimental setup, shown in \Cref{fig:experimental_setup}, is based on the PAM test bench described in~\cite{bazina2026a}. The PAM itself is a Festo DMSP-10-250 RM-CM with a nominal length of \unit[250]{mm} and a diameter of \unit[10]{mm}.
For efficient operation, contractions of up to \unit[22.5]{mm} are recommended.
A guided carriage constrains the moving end to maintain axial alignment during contraction and elongation. Displacement is measured using a Burster 8713-100 potentiometric sensor with a measuring range of 100~mm and a resolution of 0.01~mm. A Festo VPPE proportional pressure regulator accepts a 0--10~V analog command and provides an output pressure of 0.06--6~bar.

Sensor acquisition and valve actuation are handled by an NI myRIO-1900. A LabVIEW virtual instrument on the host PC relays measurement data and control commands between the myRIO and a Python control application running on a second PC via UDP.
Before each control update, the Python runtime applies a median filter to up to five displacement-sensor voltage samples received within the preceding \unit[5]{ms}. The filtered voltage is converted to displacement using an affine calibration.
The linear KPC quadratic program is formulated in CVXPY~\cite{diamond2016cvxpy,agrawal2018rewriting} and solved using CLARABEL~\cite{Clarabel_2024}.
For bilinear KPC, the local quadratic programs are assembled directly and solved through CLARABEL's native Python interface.

\subsection{Model Identification}

\begin{figure}
    \centering
    \includegraphics[width=0.8\linewidth]{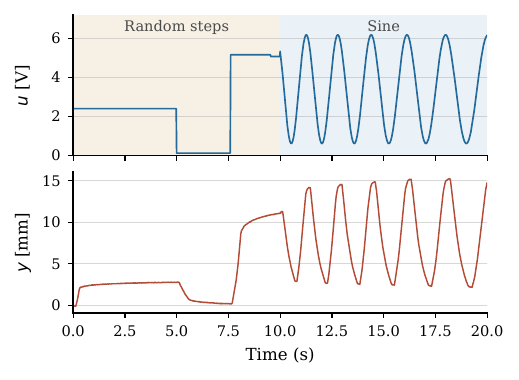}
    \caption{First \unit[20]{s} of collected training data. Random input steps and sine waves alternate for \unit[15]{min}.}
    \label{fig:training_data}
\end{figure}

\noindent  To train the Koopman models, we collect \unit[15]{min} of data from the PAM with varying control inputs.
The collection procedure alternates every \unit[10]{s} between random steps and frequency-swept sinusoids, as depicted in \Cref{fig:training_data}. Step voltages and holding times are sampled uniformly from 0--7.2~V and 0.1--5~s, respectively. Sinusoidal amplitudes are sampled uniformly from 0.2--3.6~V, and frequencies vary linearly between two randomly selected endpoints in the range 0.1--2~Hz. Offsets are chosen to keep the voltage within the admissible range.
We use data sampled at \unit[50]{Hz}, matching the modeling and control frequency.
The first \unit[70]{\%} of the data are used for training and the remaining \unit[30]{\%} for evaluation.

Input voltage and output displacement are independently min--max scaled using extrema computed from the training data, mapping their training ranges to $[0,1]$. The same transformations are applied to the evaluation data without clipping. Predictions are transformed back to physical units for evaluation.

We use a delay history with $h=10$ and compute the loss over prediction sequences of length $S=50$.
The history encoder is a multilayer perceptron with two hidden layers of width 64 and $\tanh$ activations, followed by a linear output layer producing ten learned coordinates. Together with the constant and measured-output coordinates, this gives a lifted-state dimension of $N=12$.

Training is implemented in JAX~\cite{jax2018github} using automatic differentiation and just-in-time compilation.
We use Adam~\cite{kingma2017a} with a fixed learning rate of $10^{-3}$, $\beta_1=0.9$, $\beta_2=0.999$, and $\epsilon=10^{-8}$.
Training windows are shuffled each epoch and grouped into minibatches of 64, and gradients are clipped to a global norm of 5.
Training runs for 200~epochs on a MacBook Pro with an Apple M4~Max chip and takes \unit[47.2]{s} for the linear and \unit[64.7]{s} for the bilinear Koopman model.

We evaluate prediction accuracy over a horizon of $H$ steps using $M_{\mathrm v}=13\,401$ initial delay embeddings from measured input--output histories. Starting from each embedding, we propagate the model over $H$ steps using recorded inputs. The trajectory root-mean-square error (RMSE) for prediction horizon $H$ is
$$
\mathrm{RMSE}=
\sqrt{\frac{1}{M_{\mathrm v}H}
\sum_{k=h}^{h+M_{\mathrm v}-1}
\sum_{i=1}^{H}
(y_{k+i}-\hat y_{k+i|k})^2}.
$$
Here, $y_{k+i}$ denotes the measured output from the evaluation data corresponding to the $i$th prediction from the initial delay embedding $\tilde x_k$. The same initial delay embeddings are used for $H\in\{1,30,100\}$, with results reported in \Cref{tab:koopman_prediction_accuracy}.
For single-step prediction ($H=1$), the error of the bilinear model is around \unit[30]{\%} lower than for the linear one.
For longer prediction horizons of $H=30$ (\unit[0.6]{s}) and $H=100$ (\unit[2]{s}), this reduction increases to around \unit[50]{\%}.
The bilinear model achieves lower prediction RMSE across all evaluated horizons.

\begin{table}[t]
\caption{Prediction accuracy and training time of Koopman models.}
\label{tab:koopman_prediction_accuracy}
\centering
\small
\setlength{\tabcolsep}{3.5pt}
\begin{tabular}{lcccc}
\toprule
Koopman model & \multicolumn{3}{c}{Trajectory RMSE [mm]} & Training [s] \\
\cmidrule(lr){2-4}
 & $H=1$ & $H=30$ & $H=100$ & \\
\midrule
Linear & 0.156 & 0.920 & 1.281 & 47.2 \\
Bilinear & 0.106 & 0.435 & 0.599 & 64.7 \\
\bottomrule
\end{tabular}
\end{table}

\subsection{Reference Tracking}

\noindent For accurate and smooth tracking, we choose $\beta=50$ in the KPC cost function~\eqref{eq:kpc_cost} and use a horizon of $H=30$.
The input bounds are $\underline u=\unit[0]{V}$ and $\overline u=\unit[7.2]{V}$.
For bilinear KPC, we use an input trust-region radius of
$\delta=\unit[0.5]{V}$ and perform at most three successive
linearization iterations per control update, with early termination
upon numerical convergence of the input sequence.
Both KPC schemes ran on a laptop with an Intel Core i7-1185G7 CPU, with solving times below \unit[10]{ms}.

We compare the linear and bilinear KPC schemes with a PI controller using a proportional gain of $K_p=0.65\,\mathrm{V/mm}$ and an integral gain of $K_i=2.0\,\mathrm{V/(mm\,s)}$.
The gains were selected from step-tracking experiments between \unit[10]{mm} and \unit[12]{mm}. Several candidates performed similarly; the chosen gains combined low RMSE with favorable overshoot, settling time, and input variation.
All controllers operate at \unit[50]{Hz} and use the same voltage bounds.
The PI controller includes anti-windup through conditional integration~\cite{astrom1989}.

We evaluate the tracking performance on a randomly generated reference in terms of accuracy, measured by the RMSE, and control smoothness, measured by the input total variation (TV) over the sequence $(u_k)_{k\in[0:l-1]}$:
$$\mathrm{TV} = \sum_{k=1}^{l-1}|u_k-u_{k-1}|.$$
The \unit[60]{s} reference is a B-spline of degree~3 generated by sampling 60 control points uniformly at random between \unit[0]{mm} and \unit[25]{mm}. To reduce the influence of different initial states and startup transients, we exclude the first \unit[5]{s} of each run when computing RMSE and TV.

\begin{figure}
    \centering
    \includegraphics[width=0.9\linewidth]{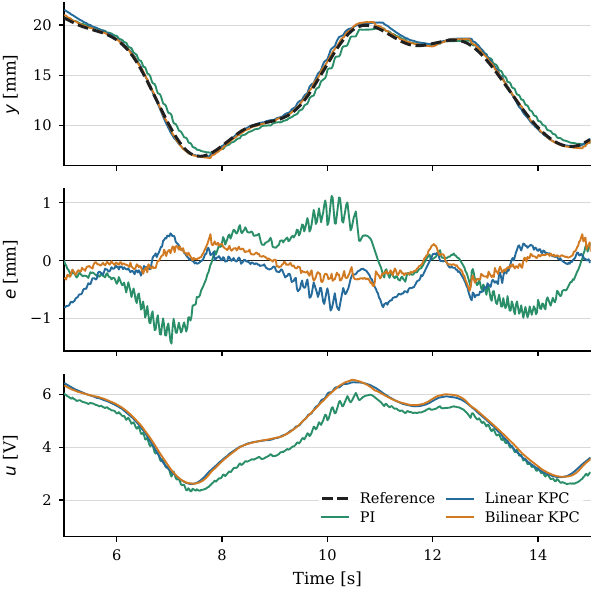}
    \caption{Displacement tracking from \unit[5]{s} to \unit[15]{s} for PI, linear KPC, and bilinear KPC. Top: measured displacement $y$ and reference $r$. Middle: tracking error $e=r-y$. Bottom: valve-command voltage $u$.}
    \label{fig:tracking}
\end{figure}

\Cref{tab:tracking_results} summarizes the metrics computed over the remaining approximately \unit[55]{s}, while \Cref{fig:tracking} shows the interval from \unit[5]{s} to \unit[15]{s}.
The PI controller lags behind the reference and, hence, achieves the highest RMSE of \unit[0.653]{mm}.
At the same time, large input fluctuations that are clearly visible in \Cref{fig:tracking} cause the highest TV.
Both KPC schemes yield comparable TV values, consistent with their shared objective function.
Compared with PI, linear and bilinear KPC reduce the tracking RMSE by factors of approximately two and three, respectively. Bilinear KPC further reduces RMSE by approximately \unit[34]{\%} relative to linear KPC.
The reduced tracking lag of the KPC schemes suggests that reference preview and model-based prediction help anticipate changes in the desired displacement. The additional improvement with bilinear KPC is consistent with its more accurate predictions.

\begin{table}[t]
\caption{Reference tracking evaluation.}
\label{tab:tracking_results}
\centering
\small
\setlength{\tabcolsep}{5pt}
\begin{tabular}{lrr}
\toprule
Controller & RMSE [mm] & TV [V] \\
\midrule
PI & 0.653 & 128.3 \\
Linear KPC & 0.317 & 75.4 \\
Bilinear KPC & 0.208 & 76.8 \\
\bottomrule
\end{tabular}
\end{table}

\section{Conclusion}
\label{sec:conclusion}

\noindent
This paper presented a data-driven Koopman-based predictive control (KPC) approach for PAM displacement tracking using valve-command and displacement measurements. Experiments showed that the bilinear Koopman model achieved lower prediction errors than the linear model.
Both resulting controllers improved tracking accuracy and reduced input variation compared with a PI controller, with bilinear KPC achieving the lowest tracking error.

These results suggest that neural-network-based Koopman modeling is suitable for learning predictive models for control of a PAM from input--output data. Future work will investigate whether more expressive Koopman models can further improve prediction and control performance, and whether online adaptation can account for modeling errors and changing operating conditions.

\section*{Acknowledgment}
\noindent The authors used OpenAI Codex to assist with manuscript
writing and editing, code development, and figure
preparation. All AI-assisted content was reviewed and
verified by the authors, who take full responsibility
for the final manuscript.

\balance

\bibliographystyle{IEEEtran}
\bibliography{references}

\end{document}